\documentclass[
amsmath,amssymb,
reprint,%
floatfix]{revtex4-2}

\usepackage{graphicx}
\usepackage{dcolumn}
\usepackage{bm}
\usepackage{xcolor}
\usepackage[utf8]{inputenc}
\usepackage[T1]{fontenc}
\usepackage{mathptmx}
\usepackage{etoolbox}

\makeatletter
\def\@email#1#2{%
 \endgroup
 \patchcmd{\titleblock@produce}
  {\frontmatter@RRAPformat}
  {\frontmatter@RRAPformat{\produce@RRAP{*#1\href{mailto:#2}{#2}}}\frontmatter@RRAPformat}
  {}{}
}%
\makeatother
\begin{document}

\preprint{AIP/123-QED}

\title[]{Near-field effects and chiral-symmetry breaking in the acoustic Su-Schrieffer-Heeger waveguide}

\author{Su Ho Cheong}
\author{Georgios Theocharis}
\author{Vassos Achilleos}
\author{Olivier Richoux}
\author{Vincent Pagneux}
\affiliation{
Laboratoire d'Acoustique de l'Universit\'{e} du Mans (LAUM), UMR 6613, Institut d'Acoustique - Graduate School (IA-GS), CNRS, Le Mans Universit\'{e}, Av.~O.~Messiaen, F-72085 LE MANS Cedex 9, France}

\date{\today}

\begin{abstract}
     The propagation of acoustic waves in waveguides provides an effective platform for studying topological
     phenomena and their properties. Recent studies have demonstrated how waveguides can be used to model the
     one-dimensional (1D) Su-Schrieffer-Heeger (SSH) model. It has been shown that an acoustic waveguide can
     be directly mapped to the 1D SSH model, which supports the presence of edge modes through chiral symmetry
     and where the widths of the waveguide directly provide the inter- and intra-site hopping parameters. This 1D
     modeling approximates the 3D problem and it ignores near-field effects. Here, by using an improved expression
     for the jump conditions of pressure at the change of cross-sections, which contains a correction length, we
     are able to achieve a more precise agreement between the eigenfrequencies of the discrete SSH model and
     those obtained from finite-element simulations. Furthermore, with the use of the improved discrete equations
     and the precise assessment of how chiral symmetry is broken, we show that disorder can be engineered so that the frequency of any chosen eigenmode is preserved to first order in the disorder strength.
\end{abstract}

\maketitle

\section{Introduction}
\label{sec:Introduction}

In recent years, topological insulators have attracted considerable attention due to their ability to host localized waves at their boundaries. These localized waves arise from the topological properties of the bulk \cite{ma_topologicalphasesinacoustics,Hasan_topologicalinsulators}. As a consequence, topological concepts have received considerable attention in the field of photonics \cite{Lu_topologicalphotonics,Haldane_opticalwaveguide,Wang_reflectionfreeonewayedgemodes}, mechanics \cite{Susstrunk_classificationoftopologicalphonons,Paulose_mechanicalmetamaterials} and acoustics \cite{Yves_topologicalsound,Xue_topologicalacoustics} for their excellent and efficient wave control abilities \cite{Ozawa_topologicalphotonics,Qi_topologicalinsulators}. Particular attention has been placed on acoustic structures \cite{Yang_topologicalacoustics, Ding_experimentalacoustics, Lu_obersvationvalley}, which often underline the importance of the symmetry of the system in harboring topological phases. The most well-known and simplest one-dimensional (1D) system hosting these topological phases is the Su-Schrieffer-Heeger (SSH) model \cite{su_solitions}, which has inter- and intra-site hopping parameters between sites. Here, the relative strength of the inter- and intra-site hopping parameters will determine the topological phase with a phase transition occurring when the inter- and intra-site hopping parameters are the same. Importantly, the SSH model has chiral symmetry (sub-lattice symmetry), which protects zero energy boundary modes in its topologically non-trivial phase.

Lately, the tight-binding model has been realized in acoustics, utilizing resonators as the lattice sites and coupling tubes between the resonators as the coupling coefficients. With this approach, it has been shown that the SSH model can be achieved, where these systems mimic the inter- and intra-site hopping parameters of the SSH model by changing the lengths of the coupling tubes \cite{Zhang_breakingchiral,chen_symmetrypreserving}. Alternatively, an approach using a waveguide made up of combined waveguide segments with alternating widths but most importantly the same lengths \cite{Liyang_observationofedgemode,Liyang_acousticgraphene,coutant_topological2dimensionalssh,Ioannou_Exsistence,Non} was also shown to be an effective system to realize the SSH model in acoustics \cite{coutant_acousticssh_2021,coutant_subwavelengthssh,tanner_applicationofquantumgraphtheory}. In the mono-mode approximation, these structures can be described as equilateral graphs, where the waveguide segments play the role of the edges and the cross-section changes play the role of the vertices. In the former method, it is shown that the coupling tubes between resonators induce on-site potential terms, which is analogous to the breaking of chiral symmetry, causing a shift of the frequencies of the non-zero energy edge modes. In the latter case, the equilateral graph description uses a mono-mode approximation (1D approximation) which does not account for the near-field effects generated by the change of cross-sections between waveguide segments.

In this work, we show that it is possible to get a precise description of how chiral symmetry is broken by utilizing a so-called correction length by extending the equilateral graph description. We follow from the work done in Ref.~\cite{coutant_acousticssh_2021} by obtaining a direct mapping of an acoustic waveguide to the SSH model. This direct mapping approach is a zeroth order asymptotic approximation in the waveguide slenderness parameter and neglects higher order effects. However, using a more effective description of the jump conditions for pressure at the change of cross-section, we derive an improved discrete SSH model, extending our asymptotic approximation to first order. This improved discrete SSH model accounts for the near-field effects generated by the transverse dimension of the acoustic waveguide which is responsible for breaking sub-lattice symmetry in the discrete model. By comparing with finite-element simulations, the improved discrete SSH model will be shown to provide more precise predictions of the acoustic behavior in the three-dimensional (3D) continuous waveguide, particularly across a wide range of waveguide geometries. Additionally, the robustness of mode eigenfrequencies under specific disorder configurations will be shown as a result of a precise expression of how chiral symmetry is broken being known.

The paper is organized as follows. In Section~\ref{sec:Reminder: The discrete model}, we remind the reader of work done in Ref.~\cite{coutant_acousticssh_2021} by mapping a 3D waveguide to an equilateral graph and obtaining a discrete model. Then, in Section~\ref{sec:The Improved Discrete Model}, we introduce the so-called correction length and use it to derive an improved discrete model. Following this, in Section~\ref{sec:The discrete SSH and Bloch formalism}, we apply our improved discrete model to the acoustic waveguide resembling the SSH model. In Section~\ref{sec:The Finite acoustic SSH}, we compare the performance of our improved discrete model to eigenvalues of finite-element simulations. We introduce disorder and show that eigenfrequencies can be preserved under an engineered disorder in Section~\ref{sec:Robustness}. Finally, we give concluding remarks in Section~\ref{sec:Conclusions}.
\section{Reminder: The discrete model}
\label{sec:Reminder: The discrete model} 
\begin{figure}[t]
    \centering
    \includegraphics[width=0.98\linewidth]{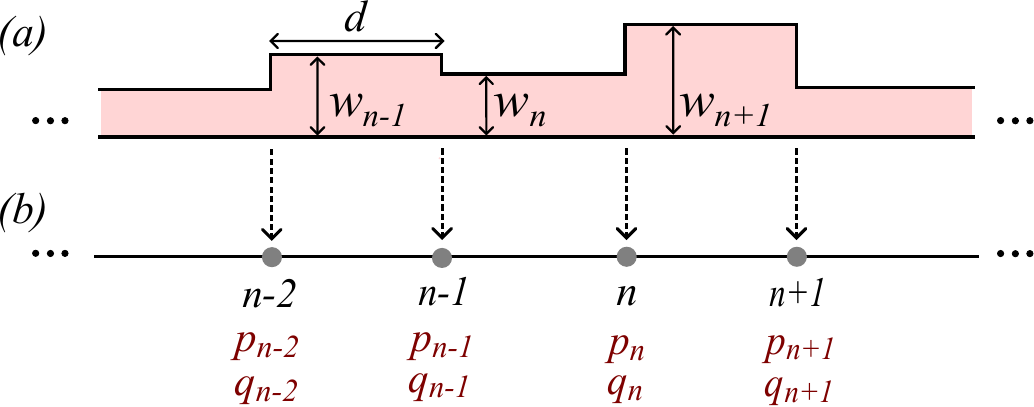}
    \caption{(a) a schematic of an acoustic waveguide with the thickness much smaller than the wavelength, where each segment has width $w_{n}$, length $d$ and Neumann BCs are applied to the hard walls. (b) the lattice model of (a) after mono-mode approximation is applied where each change of cross-section is a lattice site labeled $n$ and where the geometry of the waveguide plays the role of the inter-site hopping parameters. At each lattice site are the corresponding pressure, $p_{n}$, and flux, $q_{n}$.}
\label{fig:png_paperfigure_guide}
\end{figure}
Consider an acoustic waveguide, as shown in Fig.~\ref{fig:png_paperfigure_guide} (a). Importantly, as will be seen below, it comprises segments of equal length $d$ and it possesses various changes of cross-sections, labeled $n$, between neighboring segments. The widths of individual segments are labeled $w_{n}$. The pressure field inside this 3D waveguide (assuming no losses and where we consider a planar waveguide, with uniform thickness \(h_{z}\) with \(h_{z}<\pi/k\)) can be described by the two-dimensional (2D) Helmholtz equation
\begin{equation}
    \nabla^2  p + k^{2}p = 0,
    \label{eq:helmholtz2d}
\end{equation}
where $\nabla^2$ is the Laplacian operator, $k=\omega/c$ is the wavenumber, $c$ is the speed of sound, and $p = p(x,y)$ is the acoustic pressure field. We assume perfectly reflecting hard walls and apply Neumann boundary conditions (BC) such that $\partial_{n} p = 0$. We first assume that at low frequencies, there exists only a single propagating plane mode in each segment of the waveguide and Eq.~\eqref{eq:helmholtz2d} can be simplified to a 1D Helmholtz equation \cite{Morse_theoreticalacoustics},
\begin{equation}
    \frac{d^{2}p}{dx^{2}} + k^{2}p = 0,
    \label{eq:helmholtz1d}
\end{equation}
where now $p = p(x)$ depends only on the longitudinal direction. We assume that the aspect ratio or slenderness is small (\(w_n/d\ll1\)). This allows for a 1D approximation which states that the pressure, $p$, and the flux, $w\frac{dp}{dx}$, will be continuous at the cross-section change \cite{Dalmont_latticesoundtubes, Dalmont_discreteresonators}. We define the superscript $[^{-}]$ and $[^{+}]$ to indicate the immediate left-hand side (LHS) or right-hand side (RHS) of the $n$-th change of cross-section respectively, such that,
\begin{align}
     &p_{n}^{+} - p_{n}^{-} = 0, \label{eq:discontinuity1_p} \\
     &w_{n} \frac{dp_{n}^{-}}{dx} = w_{n+1} \frac{dp_{n}^{+}}{dx} = q_{n} .\label{eq:discontinuity1_q} 
\end{align}
Here, \(p_n\) and \(q_n\), denote respectively the pressure and flux for the discrete point \(x_n\). Following Eq.~\eqref{eq:helmholtz1d}, within the consecutive segments, wave propagation can be described using the transfer matrix which we define from the change of cross-section $n$ to $n+1$ and $n$ to $n-1$. We obtain the following four equations,
\begin{align}
    p_{n+1}^{-} &= \cos(kd)p_{n}^{+} + \frac{\sin(kd)}{k}p_{n}^{'+}, 
    \label{eq:transfermatrixpress1}\\
    p_{n+1}^{'-} &= -k\sin(kd)p_{n}^{+} + \cos(kd)p_{n}^{'+}, 
    \label{eq:transfermatrixflux1}\\ 
    p_{n-1}^{+} &= \cos(kd)p_{n}^{-} -\frac{\sin(kd)}{k}p_{n}^{'-}, \label{eq:transfermatrixpress2}\\
    p_{n-1}^{'+} &= k\sin(kd)p_{n}^{-} + \cos(kd)p_{n}^{'-}.
    \label{eq:transfermatrixflux2}
\end{align}
Then, we multiply Eq.~\eqref{eq:transfermatrixpress1} and Eq.~\eqref{eq:transfermatrixpress2} by $w_{n+1}$ and $w_{n}$ respectively, from which we then add Eq.~\eqref{eq:transfermatrixpress2} to Eq.~\eqref{eq:transfermatrixpress1}. With the use of the continuity Eqs. \eqref{eq:discontinuity1_p} and \eqref{eq:discontinuity1_q}, we eliminate the velocity terms and 
therefore write a discrete equation in terms of pressure, describing the acoustic pressure in the discrete waveguide in Fig.~\ref{fig:png_paperfigure_guide} (a) as,
\begin{equation}
    \frac{w_{n}}{w_{n} + w_{n+1}}p_{n-1} + \frac{w_{n+1}}{w_{n} + w_{n+1}}p_{n+1} = \cos(kd) p_{n}.
    \label{eq:discrete1_pressure}
\end{equation}
This mapping assumes that all the waveguide segments have the same length denoted by $d$
\cite{Dalmont_discreteresonators, Dalmont_latticesoundtubes, coutant_subwavelengthssh}.

Likewise, we may find the discrete equations in terms of flux by simply adding Eqs.  \eqref{eq:transfermatrixflux1} and \eqref{eq:transfermatrixflux2}. Then by appropriately using the continuity Eqs. \eqref{eq:discontinuity1_p} and \eqref{eq:discontinuity1_q}, a discrete equation in terms of flux is found, i.e.,
\begin{equation}
    \frac{w_{n+1}}{w_{n} + w_{n+1}}q_{n-1} + \frac{w_{n}}{w_{n} + w_{n+1}}q_{n+1} = \cos(kd) q_{n}.
    \label{eq:discrete1_velocity}
\end{equation}
We stress that the discrete equations derived here resemble exactly a typical tight binding model. Unlike the usual approaches, our method provides couplings between sites given simply by the cross-section changes between segments.
For simplicity, we only work with the flux equation for the rest of this work [Eq.~\eqref{eq:discrete1_velocity}]. 

The expression Eq.~\eqref{eq:discrete1_velocity} can be placed in the form of an eigenvalue problem such that Eq.~\eqref{eq:discrete1_velocity} corresponds to
\begin{equation}
    HQ = EQ,
    \label{eq:H}
\end{equation}
with
\begin{align}
        H = 
    \begin{pmatrix}
    \ddots & \ddots & & & &  \\
    \ddots & 0 & \frac{w_{n-1}}{(w_{n-1}+w_{n})} & & &  \\
    & \frac{w_{n+1}}{(w_{n}+w_{n+1})} & 0& \frac{w_{n}}{(w_{n}+w_{n+1})} & &  \\
    &  & \frac{w_{n+2}}{(w_{n+1}+w_{n+2})}&0&\ddots \\
    & & & \ddots & \ddots \\
    \end{pmatrix},
\end{align}
and
\begin{equation}
        Q = [...,q_{n-1},q_{n},q_{n+1}...]^{T},
        \label{eq:Q}
\end{equation}
and $E=\cos(kd)$ the eigenvalue. In this way, since the acoustic wavenumber $k$ appears only in the eigenvalue $E$, the solution, equipped with the appropriate boundary conditions, provides the discrete spectrum of the acoustic continuous waveguide.
\section{The Improved Discrete Model}
\label{sec:The Improved Discrete Model}
The discrete model of Sec.~\ref{sec:Reminder: The discrete model} is based on a zeroth order asymptotic approximation in the waveguide slenderness parameter. At this order, the acoustic pressure field is treated as a 1D approximation allowing us to couple the waveguide segments using the jump conditions Eqs.~\eqref{eq:discontinuity1_p} and \eqref{eq:discontinuity1_q}. This zeroth order approximation neglects the transverse variations of the acoustic pressure field generated locally near the change of cross-sections due to the higher order evanescent modes. To account for these higher order evanescent waves, we extend our direct mapping to a first order asymptotic approximation in the waveguide slenderness parameter by introducing a correction length to the jump conditions of pressure. 
By doing so, at the change of cross-section $n$, the pressure and flux can be precisely described by
\begin{align}
    &p_{n}^{+} - p_{n}^{-} = L_n  \frac{dp_{n}^{-}}{dx},
\label{eq:discontinuity11} \\
    &w_{n} \frac{dp_{n}^{-}}{dx} = w_{n+1} \frac{dp_{n}^{+}}{dx} = q_{n}.\label{eq:discontinuity22} 
\end{align}
These new equations state that there is actually a pressure change at the cross-section which is proportional to the longitudinal pressure derivative and  $L_{n}(k)$ is known as the correction length. The correction length, $L_{n}(k)$, is dependent on the wavenumber $k$ such that as $k \to 0$,  $L_{n}(k \to 0) = L_{0,n}$ and accounts for the near-field effects neglected in Eq.~\eqref{eq:discontinuity1_p}. Further derivation details for this expression can be found in Refs.~\cite{karal_analogousacousticalimpedence,KERGOMARD1987465}. We note that Eqs.~\eqref{eq:discontinuity11} and \eqref{eq:discontinuity22} are expressions for the change of cross-section for a sudden expansion. For a sudden contraction, the width of the narrow side and the wider side are interchanged. Using the same coordinate $x$, the flux conservation will remain unchanged but for the pressure-jump condition, the correction length multiplies the pressure derivative on the narrower side. Therefore, the separate expression for a sudden contraction is written as,
\begin{align}
    &p_{n}^{+} - p_{n}^{-} = L_{n}  \frac{dp_{n}^{+}}{dx},
    \label{eq:discontinuity111} \\
    &w_{n} \frac{dp_{n}^{-}}{dx} = w_{n+1} \frac{dp_{n}^{+}}{dx} = q_{n}. \label{eq:discontinuity222} 
\end{align}
The expression for \(L_{0,n}\) is found using the mode matching matrix when \(k=0\). A solution for \(L_{0,n}\) can be expressed in terms of two consecutive widths \(w_A\) and \(w_B\) using conformal mapping \cite{Mei_Theoryandapplicationofoceansurfacewaves}, 
\begin{equation}
    L_{0,n}(w_{A},w_{B}) = \frac{w_{A}}{\pi}\left[ \frac{1+\chi^{2}}{\chi}\ln(\frac{1+\chi}{1-\chi}) + 2\ln(\frac{1-\chi^{2}}{4\chi})\right] ,
    \label{eq:l0}
\end{equation}
where $\chi = w_{A}/w_{B}$ and we have assumed that  $w_{A}$ ($w_{B}$) is the width of the narrower (wider) waveguide segment at the junction $n$ (see Fig.~\ref{fig:png_paperfigure_guide}). We note that the only assumption made to obtain Eqs.~\eqref{eq:discontinuity11} and \eqref{eq:discontinuity22} is that there is no incident evanescent wave at the $n$-th cross-section. This assumption means that neighboring cross-section changes are spaced far enough apart such that the evanescent waves generated at the $n$-th cross-section have decayed sufficiently such that their amplitudes are negligible at cross-sections $n-1$ and $n+1$.
\newline
\newline
The derivation of the improved discrete model follows similarly from the derivation of the discrete model. We begin by considering Eqs.~\eqref{eq:transfermatrixflux1} and \eqref{eq:transfermatrixflux2} and Eqs.~\eqref{eq:discontinuity11} and \eqref{eq:discontinuity22}. From Eq.~\eqref{eq:discontinuity22}, we can write $p_{n}^{'-} = q_{n}/{w_{n}}$, $p_{n}^{'+} = q_{n}/{w_{n+1}}$ and therefore Eq.~\eqref{eq:discontinuity11} becomes $p_n^+-p_n^-=(L_{0,n}q_n)/w_n$. Adding Eq.~\eqref{eq:transfermatrixflux2} to Eq.~\eqref{eq:transfermatrixflux1} and using Eqs.~\eqref{eq:discontinuity11} and \eqref{eq:discontinuity22}, we get,
\begin{align}
    p_{n-1}^{\prime +}+p_{n+1}^{\prime -}
    &=[p_n^{-}-p_n^{+}]\,k\sin(kd)
    +[p_n^{\prime -}+p_n^{\prime +}]\cos(kd),
\end{align}
then,
\begin{align}
    \frac{q_{n-1}}{w_{n}} + \frac{q_{n+1}}{w_{n+1}} &= -L_{0,n} \frac{q_{n}}{w_{n}} k\sin(kd) + \left[ \frac{1}{w_{n}} + \frac{1}{w_{n+1}} \right]\cos(kd) q_{n},
    \label{eq:derivation}
 \end{align}
 and finally, we obtain the improved discrete equation in terms of flux,
 \begin{equation}
 \begin{split}
     \frac{w_{n+1}}{w_{n} + w_{n+1}}q_{n-1} + \frac{w_{n}}{w_{n} + w_{n+1}} &q_{n+1} + L_{0,n} \left[ \frac{w_{n+1}}{w_{n} + w_{n+1}}  \right] k \sin(kd) q_{n} \\ &= \cos(kd)q_{n}.
     \label{eq:improveddiscrete}
 \end{split}
 \end{equation}
This improved discrete model is similar to the zeroth order asymptotic approximation but contains an additional on-site term that accounts for the near-field effects at the change of cross-section.

The improved discrete equation, Eq.~\eqref{eq:improveddiscrete}, is derived from Eqs.~\eqref{eq:discontinuity11} and \eqref{eq:discontinuity22}, which are for a sudden expansion waveguide. The improved discrete equations for the sudden contraction waveguide are similarly derived but using Eqs.~\eqref{eq:discontinuity111} and \eqref{eq:discontinuity222},
  \begin{equation}
 \begin{split}
     \frac{w_{n+1}}{w_{n} + w_{n+1}}q_{n-1} + \frac{w_{n}}{w_{n} + w_{n+1}} &q_{n+1} + L_{0,n} \left[ \frac{w_{n}}{w_{n} + w_{n+1}}  \right] k \sin(kd) q_{n} \\ &= \cos(kd)q_{n}.
     \label{eq:improveddiscrete11}
 \end{split}
 \end{equation}%
 
As before,  we can express the improved discrete equation Eq.~\eqref{eq:improveddiscrete} [along with Eq.~\eqref{eq:improveddiscrete11}] as a generalised eigenvalue problem such that we have $H$ from Eq.~\eqref{eq:H} with the addition of some diagonal matrix, $A$, where,
\begin{align}
    A={\rm diag} [\tau_1L_{0,1}k\sin(kd),\;\tau_2L_{0,2}k\sin(kd),\;\ldots],
    \label{Dmatrix}
\end{align}
and \(\tau_n=w_{n+1}/(w_n+w_{n+1})\) for expansions and \(\tau_n=w_n/(w_n+w_{n+1})\) for contractions.
This new eigenvalue problem signifies that the improved discrete equation is similar to the simple discrete model, Eq.~\eqref{eq:discrete1_velocity}, except for an additional matrix which depends both on the geometry of the waveguide and the correction lengths ($L_{0,n}$). This added main diagonal matrix $A$ takes into account the near-field effects generated at the change of cross-section, as will later be shown. 
Note also that for the improved model in the limit, $\text{lim}_{L_0,n}\rightarrow 0$, we recover the discrete model of Eq.~\eqref{eq:H}.
\begin{figure}[t]
    \centering
    \includegraphics[width=0.98\linewidth]{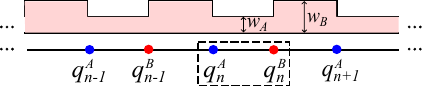}
    \caption{A schematic of a periodic acoustic waveguide with alternating widths $w_{A}$ and $w_{B}$. A unit cell (indexed as $n$), as indicated by the dashed box, contains the discrete points of a sudden contraction ($q_{n}^{A}$) and neighboring sudden expansion ($q_{n}^{B}$).}
\label{fig:inkscape_ssh_cropped}
\end{figure}
\section{The SSH model and its dispersion relation}
\label{sec:The discrete SSH and Bloch formalism}
\begin{figure*}[t]
    \centering
    \includegraphics[width=0.98\linewidth]{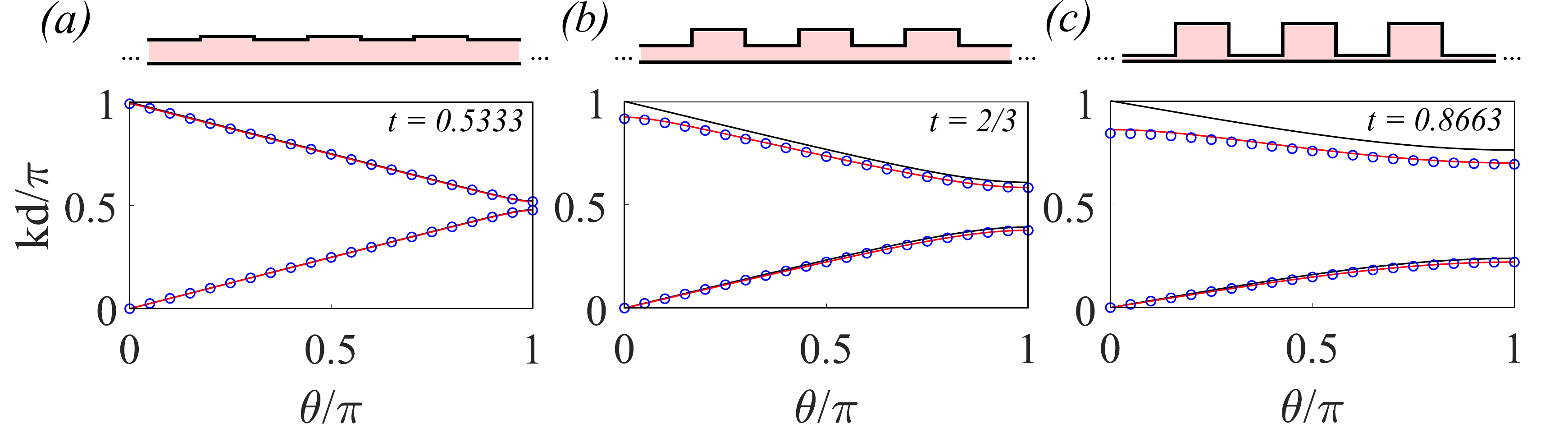}
    \caption{The Bloch dispersion relations as given by the discrete model of Eq.~\eqref{eq:bloch} (black lines), improved discrete model of Eq.~\eqref{improveddisp} (red lines) and numerical simulations (blue circles) for (a) $t = 0.5333$, (b) t = 2/3 and (c) t = 0.8663.}
    \label{fig:bloch_cropped}
\end{figure*}
To showcase the use of our improved discrete model, we now consider a periodic acoustic waveguide with alternating widths $w_{A}$ and $w_{B}$ as shown in Fig.~\ref{fig:inkscape_ssh_cropped}. This waveguide has been shown to be mapped onto the SSH model \cite{coutant_acousticssh_2021} as can be seen in Eq.~\eqref{eq:discrete1_velocity}. Here, we revise the description of the waveguide using the improved model, i.e. Eqs.~\eqref{eq:improveddiscrete} and \eqref{eq:improveddiscrete11}. Therefore, following Eqs.~\eqref{eq:improveddiscrete} and \eqref{eq:improveddiscrete11}, we obtain
\begin{align}
    s B_{n-1} + t B_{n}+\alpha A_n &= EA_{n}, \label{eq:ssheigen1} \\
    t A_{n} + s A_{n+1}+\alpha B_n  &= EB_{n}, \label{eq:ssheigen2}
\end{align}
where \(t=w_B/(w_A+w_B)\) and \(s=w_A/(w_A+w_B)\), where the normalized hopping parameters satisfy $s + t = 1$, and $A_{n} = q_{n}^{A}$ and $B_{n} = q_{n}^{B}$. In addition the contribution of the added length is equal to \begin{equation}
    \alpha = \text{max}\left(s,t \right)L_{0}k\sin(kd).
    \label{eq:a}
\end{equation}
Equations \eqref{eq:ssheigen1} and \eqref{eq:ssheigen2} describe the SSH model where the intra- and inter-site hopping parameters $t$ and $s$ are decided by the waveguide widths and in addition the correction length $L_0$ introduces a diagonal (onsite) term.

\subsubsection{Discrete SSH model}
In the zeroth order asymptotic approximation limit (non-improved discrete model), Eqs.~\eqref{eq:ssheigen1} and \eqref{eq:ssheigen2}  can be rewritten as
\begin{align}
    s B_{n-1} + t B_{n}&= EA_{n}, \label{eq:ssheigenold1} \\
    t A_{n} + s A_{n+1}  &= EB_{n},
    \label{eq:ssheigenold2}
\end{align}
which is the exact analogue of the discrete SSH model, which, when written as an eigenvalue problem reads
\begin{equation}
    H_{\rm SSH}Q = EQ,
    \label{eq:Hssh}
\end{equation}
with 
\begin{align}
        H_{SSH} = 
    \begin{pmatrix}
    \ddots & \ddots & & & &  \\
    \ddots & 0 & s & & &  \\
    & s & 0& t & &  \\
    &  & t&0&\ddots \\
    & & & \ddots & \ddots \\
    \end{pmatrix},
    \label{matrixx}
\end{align}
and,
\begin{equation}
        Q = [\dots,B_{n-1},A_{n},B_{n},\dots]^{T}.
        \label{eq:Q}
\end{equation}
In this non-improved limit it is clear that Eqs.~\eqref{eq:ssheigenold1} and \eqref{eq:ssheigenold2} and the matrix Eq.~\eqref{matrixx} are chiral symmetric. This should correspond to a symmetric spectrum  around $E=0$. This is confirmed by obtaining the 
acoustic dispersion. This can be done by assuming solutions in the form of $A_{n} = Ae^{i\theta n}$ and $B_{n} = Be^{i\theta n}$, where $\theta$ is the Bloch wavenumber and using Eqs.~\eqref{eq:ssheigenold1} and \eqref{eq:ssheigenold2} to obtain the Bloch eigenvalue problem
\begin{equation}
    \begin{pmatrix}
    0 & t+se^{-i\theta}\\ 
    t+se^{i\theta} & 0
    \end{pmatrix} \begin{pmatrix}
    A \\ 
    B
    \end{pmatrix}\equiv H_{B}
    \begin{pmatrix}
    A \\ 
    B
    \end{pmatrix} = 
    E_{B}
    \begin{pmatrix}
    A \\ 
    B
    \end{pmatrix},
    \label{eq:blochdiscrete}
\end{equation}
 with eigenvalues
\begin{equation}
    E_{B}(\theta) = \pm \sqrt{s^{2} + t^{2} + 2st\cos(\theta)}=\cos(kd).
    \label{eq:bloch}
\end{equation}
Figure~\ref{fig:bloch_cropped} compares the dispersion relation predicted by Eq.~\eqref{eq:bloch} (black solid curves) with finite-element simulations (blue circles) obtained with the MATLAB Partial Differential Equation Toolbox, for three increasing values of $t$. As $t$ increases we see the divergence of Eq.~\eqref{eq:bloch} from the finite-element analysis, particularly at higher frequencies. This discrepancy highlights the limitations of the non-improved discrete model and helps to highlight the importance of including the near-field correction terms in our improved discrete model.

%
\subsubsection{Improved discrete SSH model}
To resolve this issue, we now consider the improved discrete Eqs.~\eqref{eq:ssheigen1} and \eqref{eq:ssheigen2}, 
which in matrix form are written as 
\begin{equation}
     H_R Q = EQ, \quad \text{where} \quad H_R =  H_{\rm SSH} + \alpha(k) I.
\label{eq:Himproved}
\end{equation}
The improved model is the SSH model with an additional matrix proportional to the identity matrix. Interestingly, this indicates that the eigenstates for both models are the same. Also, the eigenfrequencies of Eq.~\eqref{eq:Himproved} are simply given by the eigenfrequencies of Eq.~\eqref{eq:Hssh} with some shift $\alpha$. 

On the other hand, an important outcome of the improved discrete model is that it predicts the breaking of the chiral symmetry. One can see this directly, since $\alpha$ in Eqs.~\eqref{eq:ssheigen1} and \eqref{eq:ssheigen2} acts as an on-site potential at each lattice site. As such, this improved discrete SSH model provides a quantitative expression for how the chiral symmetry is broken in the acoustic waveguide.

The improved dispersion relation can be obtained using the Bloch eigenvalue problem. Following  Ref.~\cite{Malte_topologicalstatesprotectedbyhiddensymmetry}, Eqs.~\eqref{eq:ssheigen1} and \eqref{eq:ssheigen2} can be written as
\begin{equation}
    H_{B}
    \begin{pmatrix}
    A \\ 
    B
    \end{pmatrix} = 
    \tilde{E}_{B}
    \begin{pmatrix}
    A \\ 
    B
    \end{pmatrix},
    \label{eq:blochimproved}
\end{equation}
where $\tilde{E}_{B} = E_{B} - \alpha(k)$, with $E_{B} = \cos(kd)$. Using the eigenvalues of $H_{B}$, the improved acoustic dispersion relation is
\begin{align}
&\pm\sqrt{s^{2} + t^{2} + 2st\cos(\theta)}=\cos(kd)-
\alpha(k).
\label{improveddisp}
\end{align}
%
For each Bloch wavenumber $\theta$, this equation is solved for the acoustic wavenumber $k$.
The dispersion relation given by Eq.~\eqref{improveddisp} is depicted with the red solid line in Fig.~\ref{fig:bloch_cropped} where it appears to follow accurately the corresponding numerics verifying our theoretical results. Note that due to the additional term $\alpha(k)$, the spectrum is no longer symmetric about $E=0$.
\section{The Finite-sized acoustic SSH}
\label{sec:The Finite acoustic SSH}
\subsection{Spectrum of eigenfrequencies}
\label{ssec:Spectrum of eigenfrequencies}
\begin{figure}[t]
    \centering
    \includegraphics[width=0.98\linewidth]{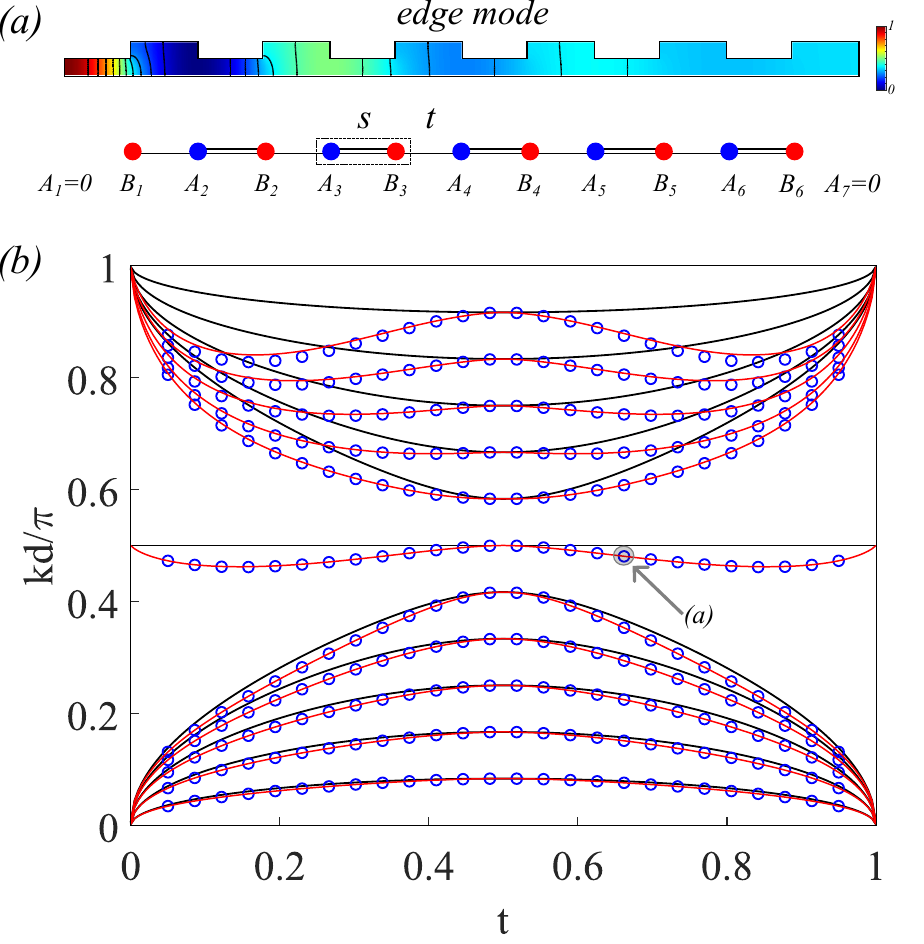}
    \caption{(a) Top: The acoustic pressure field of the edge mode for a waveguide with $N = 11$, $t = 2/3$ and $\sigma = 3/4$. Bottom: The corresponding discrete lattice indicating the inter- and intra-site hoppings $s$ and $t$. (b) The eigenfrequencies for the waveguide in (a), obtained using the discrete SSH model \eqref{eq:Hssh}, improved discrete SSH model \eqref{eq:Himproved} and finite-element  simulations with black solid line, red solid line and blue circles respectively.}
    \label{fig:inkscape_acousticssh2_cropped}
\end{figure}

We now further assess the effectiveness of our improved discrete SSH model by considering finite sized acoustic waveguides, which allows us to investigate edge modes in addition to the bulk spectrum. Such an acoustic waveguide is shown in Fig.~\ref{fig:inkscape_acousticssh2_cropped} (a) and shows a single edge mode localized at one end of the waveguide. Here, we consider \(N_S=12\) waveguide segments of alternating widths. Each waveguide segment has length \(d\), and we consider a rigidly terminated acoustic waveguide. In Fig.~\ref{fig:inkscape_acousticssh2_cropped} (a), the corresponding SSH lattice model is shown below the acoustic waveguide. The corresponding finite eigenvalue problems for either the discrete Eq.~\eqref{eq:Hssh} or the improved discrete Eq.~\eqref{eq:Himproved} will correspond to $N \times N$ matrices for $H_{\rm SSH}$ and $H_R$. Here $N$ is the number of discrete lattice sites with non-zero $q_{n}$ and $N_{S} = N+1$. We define the dimensionless geometric parameter $\sigma=(w_A+w_B)/d$, which controls the transverse size of the waveguide relative to the segment length. Varying $\sigma$ at fixed $t$ scales both widths while preserving their ratio.
\begin{figure}[t]
    \centering
    \includegraphics[width=0.98\linewidth]{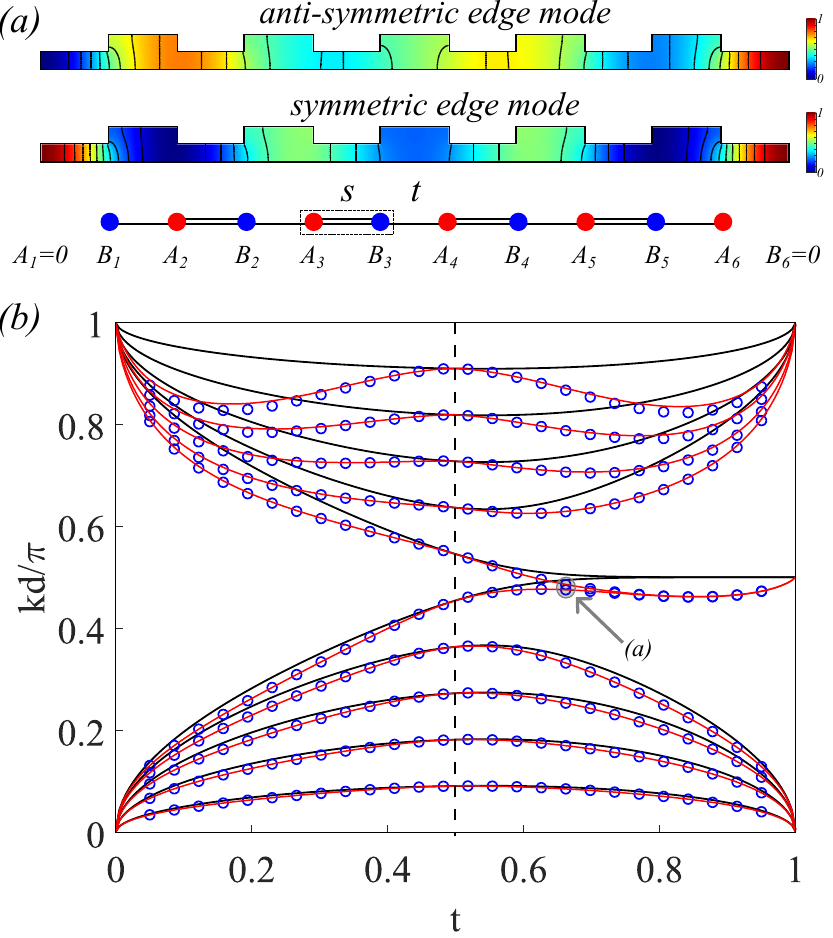}
    \caption{Similar to Fig.~\ref{fig:inkscape_acousticssh2_cropped} but for a waveguide with the number of sites, $N = 10$, resulting in the anti-symmetric edge mode and the symmetric edge mode in the topologically non-trivial phase $(t>1/2)$. The black dashed line indicates the topological transition point, $t = 1/2$.}
    \label{fig:inkscape_acousticssh1_cropped}
\end{figure}
The resulting spectrum is illustrated in 
Fig.~\ref{fig:inkscape_acousticssh2_cropped} (b) for a case with $w_{A}$ and $w_{B}$ such that $\sigma = 3/4$ while we vary the aspect ratio $t$.

The discrete SSH model shown with the solid black lines in Fig.~\ref{fig:inkscape_acousticssh2_cropped} strictly follows the  1D SSH model, and predicts the existence of  a symmetric  spectrum with respect to $kd/\pi =0.5$ ($E = 0$) due to chiral symmetry. In addition, since we have chosen a lattice with an odd number of sites (here $N=11$), chiral symmetry also ensures the existence of an edge mode at $kd/\pi =0.5$ ($E = 0$) for any value of $t$ as indicated by the straight horizontal black line.

We remark on the limitations of the SSH model. As previously mentioned, since this is a zeroth order asymptotic approximation in the waveguide slenderness parameter, we neglect local variations of the acoustic field in the transverse dimension generated by the higher order evanescent waves at the change of cross-section. Here, in Fig.~\ref{fig:inkscape_acousticssh2_cropped} (b), comparing the finite-element  analysis to the SSH model without improvement, we see discrepancies in the respective eigenfrequencies as the SSH model is of zeroth order and the finite-element  analysis includes the higher order corrections. It is clear from the finite-element  analysis in Fig.~\ref{fig:inkscape_acousticssh2_cropped} (b), that including these higher order correction terms will break chiral symmetry as the spectrum is no longer symmetric around $E = 0$.



However, the deviation from chiral symmetry is well captured by the improved model 
as depicted by the red solid line in Fig.~\ref{fig:inkscape_acousticssh2_cropped} (b),  where this model follows the numerical results accurately for all the range of $t$.

We extend this analysis to an acoustic SSH waveguide with an even number of sites, \(N=10\), with the same parameters as those considered in Fig.~\ref{fig:inkscape_acousticssh2_cropped}. By choosing an even number of lattice sites, we obtain two different topological phases resulting in the spectrum shown in Fig.~\ref{fig:inkscape_acousticssh1_cropped} (b). We can distinguish the topologically non-trivial and trivial phase by the presence or absence of in-gap modes depending on the value of \(t\). Here, we also compare the discrete SSH model (solid black line) and the improved discrete SSH model (solid red line) to the finite-element simulations (blue circles). Looking at the spectrum of eigenfrequencies obtained using the discrete SSH model in Fig.~\ref{fig:inkscape_acousticssh1_cropped} (b), we note the existence of the two topological phases. Firstly, when $s>t$, the system will be topologically trivial, resulting in no edge modes. Secondly, when $t> s$, is the topologically non-trivial phase, which can be distinguished by the emergence of two edge modes. These edge modes, which are located in the spectrum band gap, correspond to modes whose eigenstates are localized on the edges of the waveguide as observed in Fig.~\ref{fig:inkscape_acousticssh1_cropped} (a). 

Like in the case with $N = 11$ in Fig.~\ref{fig:inkscape_acousticssh2_cropped}, we observe similar results for $N = 10$ in Fig.~\ref{fig:inkscape_acousticssh1_cropped} with the eigenfrequencies from the improved discrete SSH model closely agreeing with the eigenfrequencies obtained from the finite-element simulations.
\subsection{Accuracy of the improved discrete SSH model}
\label{ssec:Stretching}
\begin{figure}[t]
    \centering
    \includegraphics[width=0.98\linewidth]{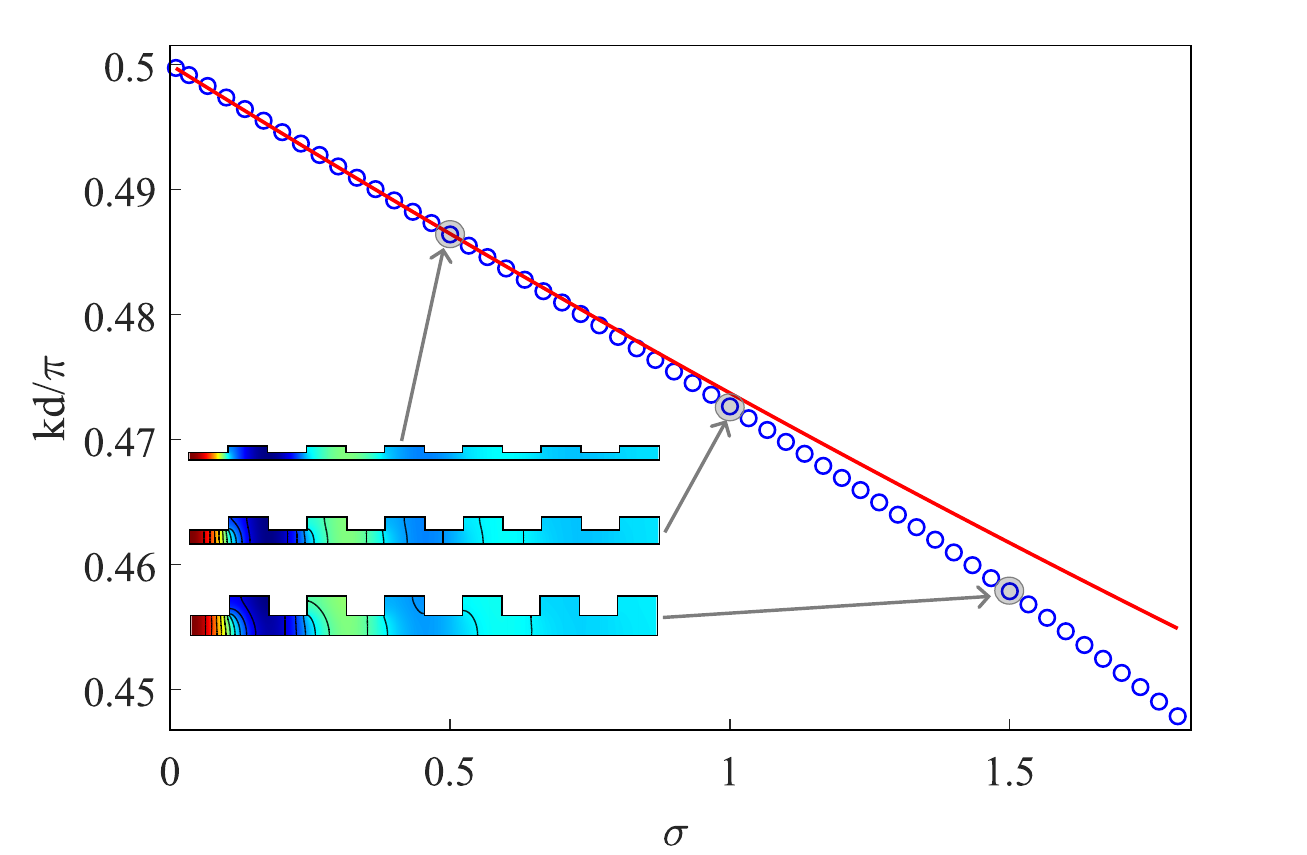}
    \caption{Evolution of the edge mode eigenfrequencies for a waveguide with the number of sites, $N= 11$, for the finite-element simulations (blue circles) and the improved discrete SSH model \eqref{eq:Himproved} (solid red line) between $0 \leq \sigma \leq 1.8$. The aspect ratio and length are kept constant such that $t = 2/3$ and $d=1$. The corresponding acoustic pressure fields of the edge mode are shown as inset figures at $\sigma = 1/2$, $\sigma = 1$ and $\sigma = 3/2$.}
    \label{fig:N11_aspect_stretch_cropped}
\end{figure}
\begin{figure}[t]
    \centering
    \includegraphics[width=0.98\linewidth]{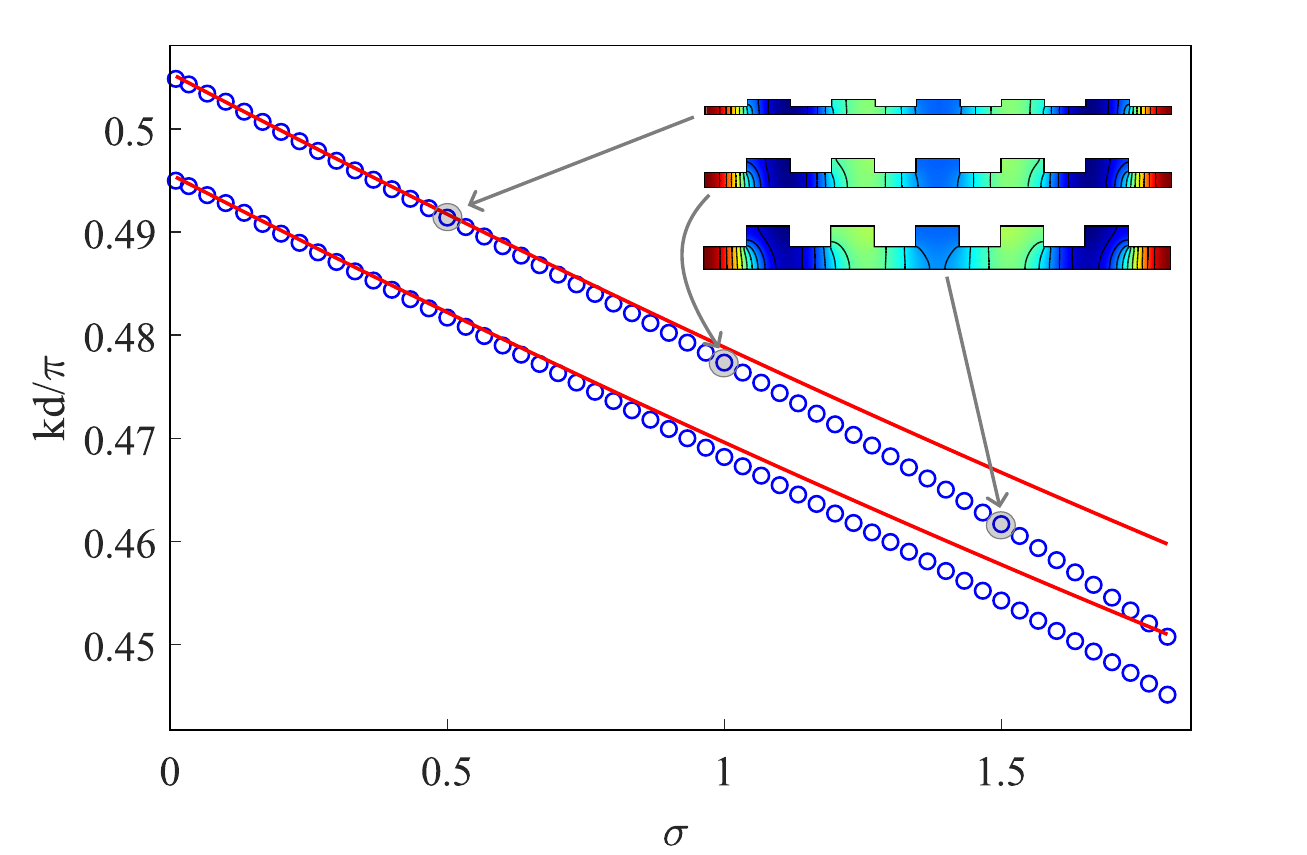}
    \caption{Similar to Fig.~\ref{fig:N11_aspect_stretch_cropped} but for a waveguide with the number of sites, $N = 10$. The inset figures show the symmetric edge mode's corresponding acoustic pressure field at $\sigma = 1/2$, $\sigma = 1$ and $\sigma = 3/2$.}
    \label{fig:N11_aspect_stretch_odd_cropped}
\end{figure}
We observed in Fig.~\ref{fig:inkscape_acousticssh2_cropped} (b) and Fig.~\ref{fig:inkscape_acousticssh1_cropped} (b) the good agreement between the improved discrete SSH model and the finite-element simulations. The results obtained in Fig.~\ref{fig:inkscape_acousticssh2_cropped} and Fig.~\ref{fig:inkscape_acousticssh1_cropped} were for relatively slender acoustic waveguides. We now analyze the accuracy of the improved discrete model for non-slender waveguides. Therefore, for an acoustic waveguide with $N = 11$, we fix $t=2/3$ and $d = 1$ while increasing $\sigma$ with the results shown in Fig.~\ref{fig:N11_aspect_stretch_cropped}. In Fig.~\ref{fig:N11_aspect_stretch_cropped}, we follow the evolution of the edge mode eigenfrequencies for both the finite-element simulations (blue circles) and the improved discrete SSH model (solid red line) as we increase $\sigma$. The improved discrete SSH model agrees well with the finite-element simulations for small $\sigma$. At larger $\sigma$, discrepancies increase because evanescent coupling between neighboring junctions, neglected in the improved model, becomes significant. Note that as $\sigma \to 0$, we approach the eigenfrequency obtained from the discrete SSH model for both the improved discrete SSH model and the finite-element simulations. 

We obtain a result similar to Fig.~\ref{fig:N11_aspect_stretch_cropped} for an acoustic waveguide with $N = 10$, which is shown in Fig.~\ref{fig:N11_aspect_stretch_odd_cropped}. Here, like in the case for $N = 11$, as we increase $\sigma$, the agreement between the finite-element simulations and the improved discrete SSH model diverges.
\section{Disorder and Robustness}
\label{sec:Robustness}
\begin{figure}[t]
    \centering
    \includegraphics[width=0.98\linewidth]{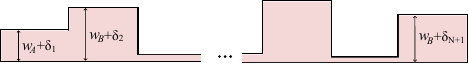}
    \caption{A schematic of a disordered acoustic SSH waveguide consisting of the periodic waveguide with additional widths added to each waveguide segment labeled $\delta_{n}$, each randomly chosen from a uniform distribution $\delta_n \in [-\Delta,\Delta]$.}
    \label{fig:inkscape_waveguide_robust_cropped}
\end{figure}
In the discrete SSH model, chiral symmetry protects the zero-energy edge mode against symmetry-preserving disorder. The robustness of edge modes and persistence of their properties under perturbations have been well studied \cite{coutant_acousticssh_2021}. However, in our acoustic SSH waveguide, near-field effects cause the edge mode to be no longer protected against geometric perturbations. Consequently, introducing disorder in the waveguide segments shifts the zero-energy edge mode. We next use the precise expressions for these shifts in our improved discrete SSH model to identify disorder configurations that preserve the eigenfrequency of the edge mode (or any eigenfrequency in the spectrum). We now introduce disorder to the widths as shown in Fig.~\ref{fig:inkscape_waveguide_robust_cropped}, where $\delta_{n}$ represents the disorder. The $\delta_{n}$'s are independently chosen randomly from a uniform distribution $\delta_{n} \in \left( 
-\Delta, \Delta \right]$. Then from Eq.~\eqref{eq:Himproved}, the eigenvalue problem for the disordered waveguide becomes,
\begin{equation}
   H_D Q = EQ,
\label{eq:Hdisorderedimproved}
\end{equation}
with,
{\small
\setlength{\arraycolsep}{1pt}
\begin{equation}
H_D =
\begin{pmatrix}
\ddots & \ddots & & & \\
\ddots & \alpha_{n-1}
& \dfrac{w_B+\delta_{n-1}}
        {\sigma+\delta_{n-1}+\delta_n} & & \\[6pt]
& \dfrac{w_B+\delta_{n+1}}
        {\sigma+\delta_n+\delta_{n+1}}
& \alpha_n
& \dfrac{w_A+\delta_{n}}
        {\sigma+\delta_n+\delta_{n+1}} & \\[6pt]
& & \dfrac{w_A+\delta_{n+2}}
          {\sigma+\delta_{n+1}+\delta_{n+2}}
& \alpha_{n+1} & \ddots \\
& & & \ddots & \ddots
\end{pmatrix},
\label{eq:disordered_matrix}
\end{equation}
}
where the main diagonal elements are given as,
\begin{align}
    \alpha_{n} &= \frac{w_{B} + \delta_{n+1}}{\sigma + \delta_{n} + \delta_{n+1}} \bar{L}_{0,n} k \sin(kd), \quad \text{for a sudden expansion}, \\
    \alpha_{n} &= \frac{w_{B} + \delta_{n}}{\sigma + \delta_{n} + \delta_{n+1}} \bar{L}_{0,n} k \sin(kd), \quad \text{for a sudden contraction},
\end{align}
and where $\bar{L}_{0,n}$ is the correction length with the added disorder on the widths of $w_{A}$ and $w_{B}$ ($\bar{L}_{0,n} = L_{0}(w_{A} + \delta_{n}, w_{B} + \delta_{n+1})$ for expansions and $\bar{L}_{0,n} = L_{0}(w_{A} + \delta_{n+1}, w_{B} + \delta_{n})$ for contractions). We define a perturbed matrix, $D$, such that,
\begin{align}
D = H_{D} - H_{R}.
\end{align}
Here $D$ describes the changes induced by the disorder parameters $\delta_n$ on $H_{R}$. When all $\delta_n=0$, this implies $D = 0$ and the disordered matrix reduces to $H_D=H_R$. 

We recall that, since $H_{R} = H_{SSH} + \alpha I$, $H_R$ and $H_{\mathrm{SSH}}$ share the same eigenstates, with the eigenvalues shifted by $\alpha$. Therefore, following perturbation theory, we use the eigenstates of $H_{SSH}$ as the unperturbed basis. We express $\delta_{n} = \epsilon\hat{\delta}_{n}$, where $\hat{\delta}_{n} \in \left( -1,1 \right]$ and $\epsilon$ is our small parameter. Doing this, we rewrite $D$ as a Taylor expansion such that,
\begin{equation}
    D =\epsilon D_{1} +\mathcal{O}(\epsilon^{2}). 
    \label{eq:taylor}
\end{equation}
Given the $m$th eigenvalue, $E_{m}$, and eigenstate, $Q_{m}$, in Eq.~\eqref{eq:Hdisorderedimproved}, the respective Taylor expansions are written as,
\begin{align}
    E_{m} &=E_{m}^{(0)} + \epsilon E_{m}^{(1)} +\mathcal{O}(\epsilon^{2}), \label{eq:E} \\
    Q_{m} &=Q_{m}^{(0)} + \epsilon Q_{m}^{(1)} +\mathcal{O}(\epsilon^{2}) \label{eq:Q}.
\end{align}
For a non-degenerate eigenvalue, the first-order eigenvalue correction is
\begin{align}
    E_{m}^{(1)} = \frac{Q^{(0)T}_{m}D_{1}Q_{m}^{(0)}}{Q_{m}^{(0)T}Q_{m}^{(0)}}.
    \label{eq:fopt}
\end{align}
We rewrite $D_{1}$ as a summation such that,
\begin{equation}
    D_{1} = \sum^{N+1}_{n=1} \hat{\delta}_{n}C_{n},
    \label{eq:summation}
\end{equation}
(see Appendix~\ref{sec:form} for more information about the matrix of coefficients $C_{n}$). We, therefore, utilize first-order perturbation theory, Eq.~\eqref{eq:fopt}, where Eq.~\eqref{eq:summation} is our perturbed matrix.

Our goal, as stated before, is to find disorder configurations (i.e. engineer the disorder) such that the eigenfrequency of the disordered waveguide is preserved, i.e. $E_{m}^{(1)} = 0$. We therefore require that,
\begin{equation}
     \sum_{n=1}^{N+1} \hat{\delta}_{n}\left[ Q_m^{(0)T} C_{n} Q^{(0)}_{m}\right] = 0,
    \label{eq:final}
\end{equation}
Thus, Eq.~\eqref{eq:final} gives us a linear equation to solve such that,
\begin{equation}
    \Lambda^{T} X = 0,
    \label{eq:linearsystem}
\end{equation}
where $X = \begin{pmatrix}
    \hat{\delta}_{1} & \hat{\delta}_{2} & \hat{\delta}_{3} & \dots & \hat{\delta}_{N} & \hat{\delta}_{N+1}
\end{pmatrix}^{T}$ and $\Lambda$ is a vector defined from $ \Lambda_{n} = Q_{m}^{(0)T} C_{n} Q_{m}^{(0)}$. Equation \eqref{eq:linearsystem} imposes one constraint on $N+1$ disorder degrees of freedom (dofs). We therefore randomly choose $N$ disorder dofs and determine the unknown dof (its position given by $n_{*}$) in order to satisfy Eq.~\eqref{eq:linearsystem}. We choose the position of the unknown dof, to be where the eigenmode amplitude is the largest such that we avoid needing an excessive $\hat{\delta}_{n_{*}}$ value. Note that with $N+1$ dofs it is possible to impose several constraints in order to keep robust more than just the mode $m$: with two constraints for instance, the edge mode plus a bulk mode can be made to be robust.

\subsection{Engineered disorder for an odd number of cross-section changes}
\label{ssec:Non-degenerate eigenfrequencies}

\begin{figure}[t]
    \centering
    \includegraphics[width=0.98\linewidth]{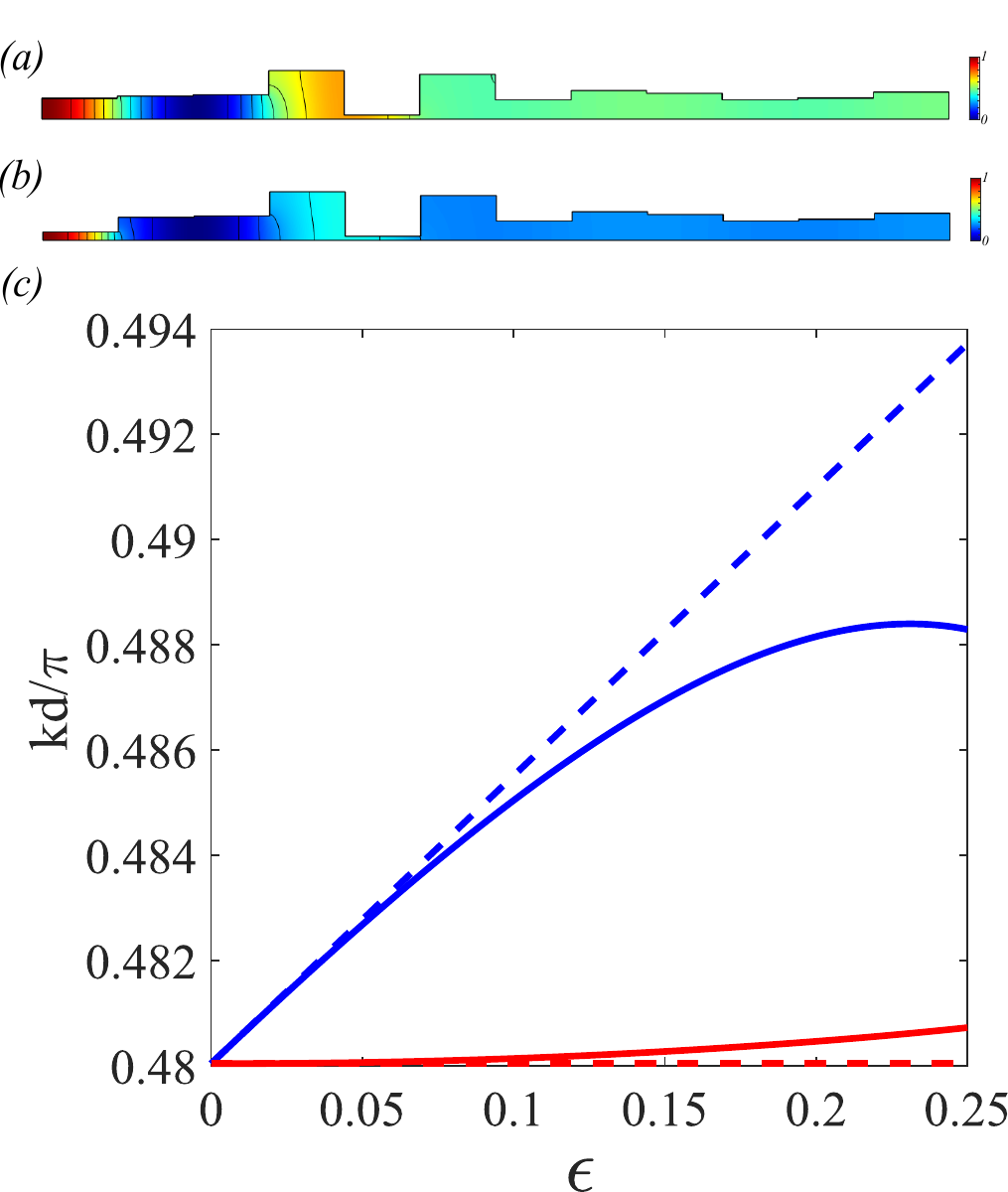}
    \caption{(a) the edge mode pressure field for an acoustic waveguide with $w_{A} = 1/4$, $w_{B} = 1/2$ and $N = 11$ but with added disorder (unrestricted disorder) such as that in Fig.~\ref{fig:inkscape_waveguide_robust_cropped} where every $\delta_{n} = \epsilon\hat{\delta}_{n}$ is randomly chosen from the uniform distribution $\hat{\delta_{n}} \in \left( -1, 1 \right]$ and $\epsilon = 0.25$. (b) similar to (a) but for restricted disorder where $\hat{\delta}_{2}$ to $\hat{\delta}_{12}$ are the same as in (a) but $\hat{\delta}_{1}$ is determined to satisfy Eq.~\eqref{eq:linearsystem}. (c) the evolution of the edge mode eigenfrequency for increasing disorder strength $\epsilon$ for the unrestricted disorder (blue curves) and the restricted disorder (red curves). The solid colored lines indicate when we calculated the eigenfrequency explicitly using Eq.~\eqref{eq:Hdisorderedimproved} while the dashed colored lines indicate when we calculated the eigenfrequency using first order perturbation theory.}
    \label{fig:fig_1realisation_disorder}
\end{figure}

We label disorder configurations that do and do not satisfy Eq.~\eqref{eq:linearsystem} as "restricted disorder" and "unrestricted disorder" respectively and we compare the performance of both disorder cases at preserving the edge mode eigenfrequency. We consider a waveguide with \(N=11\), \(\sigma=3/4\) and \(t=2/3\), perturbed by \(\delta_n=\varepsilon\hat{\delta}_n\). We see the edge mode of the unrestricted and restricted disordered waveguide in Fig.~\ref{fig:fig_1realisation_disorder} (a) and (b) respectively. The edge mode in both cases is localized on the LHS of the acoustic waveguide similar to Fig.~\ref{fig:inkscape_acousticssh2_cropped} (a). Figure~\ref{fig:fig_1realisation_disorder} (c) compares the edge mode eigenfrequency under unrestricted (blue) and restricted (red) disorder as $\epsilon$ increases. The two configurations share the same perturbations \(\hat{\delta}_2,\dots,\hat{\delta}_{12}\); with only \(\hat{\delta}_1\) differing, being chosen randomly for unrestricted disorder and determined by Eq.~\eqref{eq:linearsystem} for restricted disorder. We further derive the approximate eigenfrequency from first order perturbation theory (dashed lines) and explicitly from Eq.~\eqref{eq:Hdisorderedimproved} (solid lines). First order perturbation theory predicts a linear eigenfrequency shift for unrestricted disorder and no shift for restricted disorder. Solutions of Eq.~\eqref{eq:Hdisorderedimproved}  for both the unrestricted and restricted disorder deviate from these predictions by terms of order \(\varepsilon^2\).

\begin{figure*}[t]
    \centering
    \includegraphics[width=0.98\linewidth]{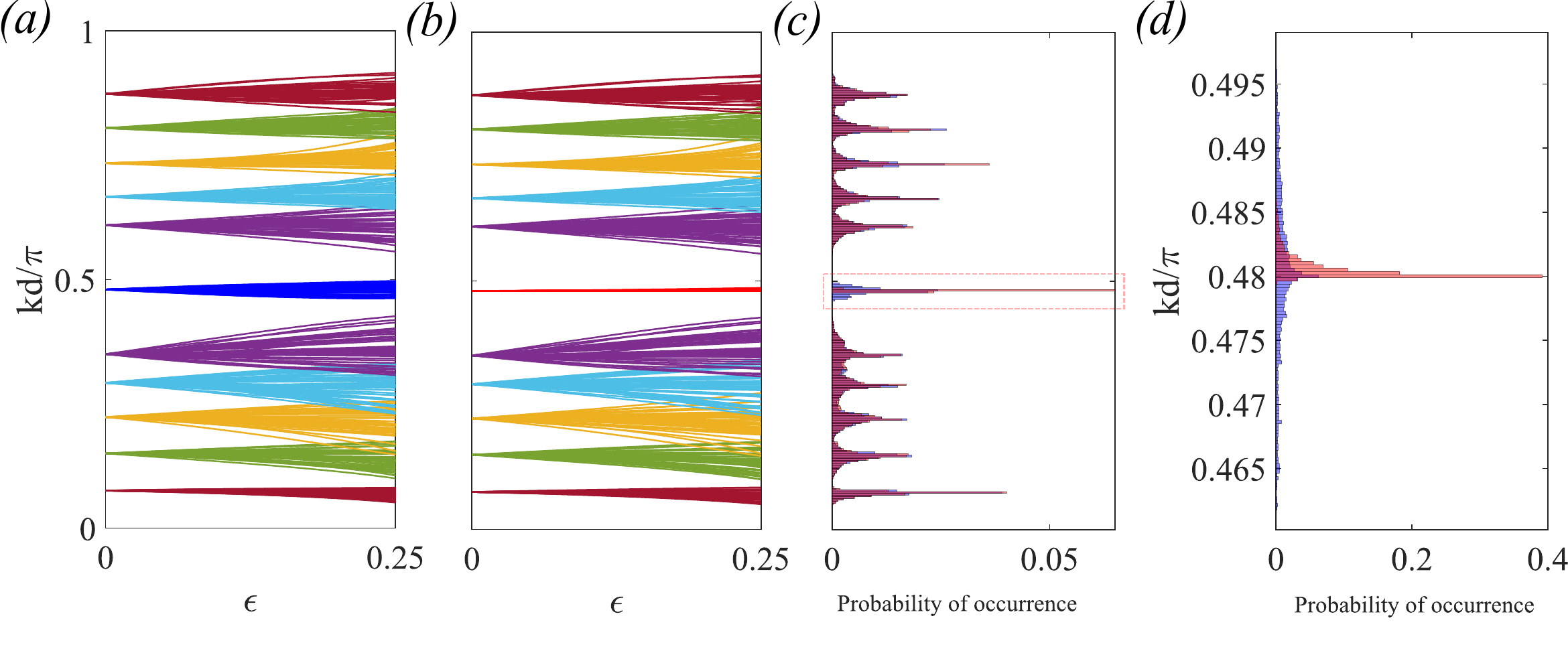}
    \caption{ (a) Evolution of the spectrum of eigenfrequencies for $0 < kd/\pi < 1$ for an acoustic SSH waveguide with $N = 11$ sites, $d=1$, $w_{A} = 1/4$ and $w_{B} = 1/2$, while the disorder strength, $\epsilon$, increases for 50 disorder realizations between  $0 \leq \epsilon \leq 0.25$. We choose $\delta_{n}$'s from an unrestricted disorder space such that $\delta_{n} = \epsilon \hat{\delta}_{n}$ where $\hat{\delta}_{n} \in (-1,1]$. The blue curves show the evolution of the edge mode. (b) similar to (a) but for a restricted disorder space where Eq.~\eqref{eq:linearsystem} is satisfied and the robustness of the edge mode (red curves) is maintained. The $\hat{\delta}_{n_{*}}$ is $\hat{\delta}_{1}$. (c) a normalized histogram of the eigenfrequencies in (a) and (b) with the blue colored histograms representing the eigenfrequencies in (a) and the red histograms representing the eigenfrequencies in (b). The red dashed box represents the area of the zoomed in plot of (d) a normalized histogram of the eigenfrequencies of the edge mode in (a) (blue curve) and (b) (red curve).}
    \label{fig:histogram_cropped}
\end{figure*}

We now consider 50 realizations of disorder using finite-element simulations with the initial acoustic waveguide setup the same as in Fig.~\ref{fig:fig_1realisation_disorder}. Figures~\ref{fig:histogram_cropped} (a) and (b) show the 11 eigenfrequencies in \(0<kd/\pi<1\) under unrestricted and restricted disorder respectively. Figure~\ref{fig:histogram_cropped} (c) compares their normalized histograms for unrestricted (blue) and restricted (red) disorder, with Fig.~\ref{fig:histogram_cropped} (d) showing a zoomed in area of the edge mode eigenfrequency distribution. While the bulk mode distributions remain similar for both the unrestricted and restricted disorder cases, the restricted disorder produces a narrower edge-mode distribution since this is the targeted mode that satisfies Eq.~\eqref{eq:linearsystem}. This demonstrates the enhanced ability of the restricted disorder at preserving the eigenfrequency.


\subsection{Engineered disorder for an even number of cross-section changes}
\label{ssec:Quasi-degenerate eigenfrequencies}

For the case when \(N\) is even, this will result in two edge modes like that shown in Fig.~\ref{fig:inkscape_acousticssh1_cropped} (a). In the topologically non-trivial phase these edge modes will be degenerate in the thermodynamic limit and quasi-degenerate in the finite case. The quasi-degeneracy of these edge modes is given by the fact that their values are separated by a value $\eta$. For large values of \(N\), the difference of the two edge mode eigenvalues becomes exponentially small and degenerate perturbation theory should be invoked. Here, however, we stick to non-degenerate perturbation theory assuming that our $N$ is not large.


\begin{figure}[t]
    \centering
    \includegraphics[width=0.98\linewidth]{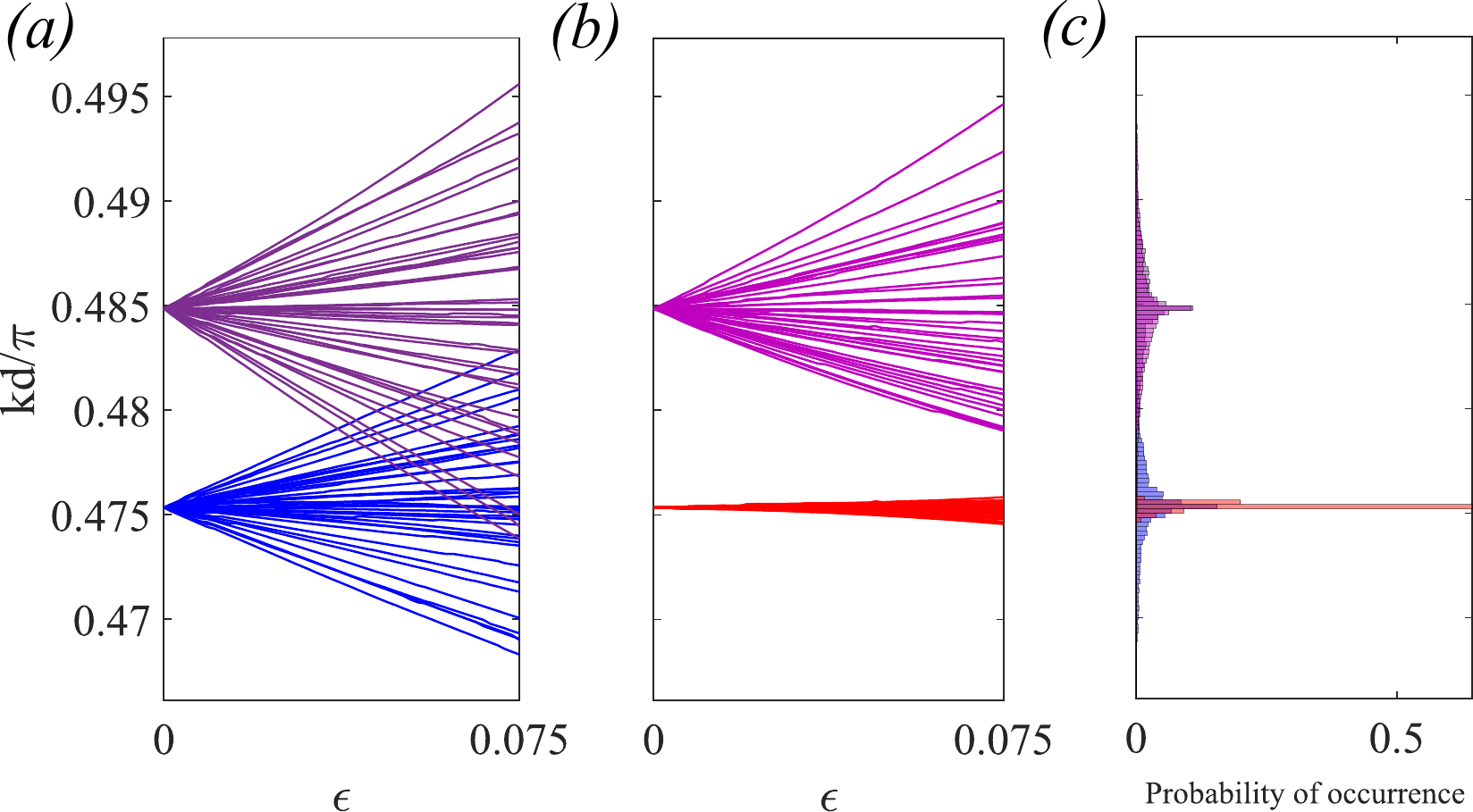}
    \caption{(a), (b) and  (c) similar to Fig.~\ref{fig:histogram_cropped} (a), (b) and  (d) but for an acoustic SSH waveguide with sites $N = 10$ resulting in two edge modes in the topologically non-trivial phase, while the disorder strength, $\epsilon$, increases for 50 disorder realizations between $0 \leq \epsilon \leq 0.075$. We choose $\delta_{n}$'s from an unrestricted disorder space such that $\delta_{n} = \epsilon \hat{\delta}_{n}$ where $\hat{\delta}_{n} \in (-1,1]$ and are mirror-symmetric. (a) shows the evolution of the spectrum for increasing $\epsilon$ from an unrestricted disorder space, where the blue curves represent 50 disorder realizations of the first edge mode and the purple curves represent 50 disorder realizations of the second edge mode. (b) similar to (a) but for increasing $\epsilon$ from a restricted disorder space, where the robustness of the first edge mode is maintained using Eq.~\eqref{eq:linearsystem}, with the red curves representing 50 disorder realizations of the first edge mode and the light purple curves representing 50 disorder realizations of the second edge mode. (c) the normalized histogram of the first edge mode in (a) (blue bars) and (b) (red bars) and the second edge mode in (a) (purple bars) and (b) (pink bars).}
    \label{fig:histogram_degenerate_symmetric_cropped}
\end{figure}

We therefore consider an acoustic waveguide setup as shown in Fig.~\ref{fig:inkscape_acousticssh1_cropped} (a) where $N = 10$. This results in two quasi-degenerate edge modes, indexed as $e_{1}$ and $e_{2}$. Following the analysis of Fig.~\ref{fig:histogram_cropped}, we follow the two edge mode eigenfrequencies as \(\epsilon\) increases over 50 disorder realizations. Figures~\ref{fig:histogram_degenerate_symmetric_cropped} (a) and (b) show unrestricted and restricted disorder, respectively, with the latter satisfying Eq.~\eqref{eq:linearsystem} for mode \(e_1\). Figure~\ref{fig:histogram_degenerate_symmetric_cropped} (c) compares the normalized histograms for \(e_1\) (unrestricted: blue; restricted: red) and \(e_2\) (unrestricted: purple; restricted: pink).



Figure~\ref{fig:histogram_degenerate_symmetric_cropped} (c) shows similar distributions for mode \(e_2\) under both disorder types, consistent with the constraint in Eq.~\eqref{eq:linearsystem} targeting only \(e_1\). When observing \(e_1\), restricted disorder produces a substantially narrower distribution, indicating enhanced eigenfrequency preservation.

\section{Conclusions}
\label{sec:Conclusions}
 The improved discrete SSH model differs from the standard discrete SSH model in that it has an explicit first-order expression describing how chiral symmetry is broken due to the near-field effects. Through comparisons with finite-element simulations, the improved discrete SSH model demonstrated greater accuracy in predicting the acoustic behavior of a 3D continuous waveguide, especially for varying waveguide geometries. In the periodic case, the acoustic problem is exactly the SSH problem with a frequency-dependent shift. Any SSH property, such as the spectrum, density of states, Green's function or Zak phase, therefore carries over to the acoustic waveguide through a monotonic change of the frequency variable. The topological invariants are unchanged and only the frequency axis is changed. Furthermore, we explored the preservation of the edge mode eigenfrequencies under engineered disorder configurations by utilizing the resulting understanding of chiral symmetry breaking.

\section*{Data Availability}
The data and code that support the findings of this article
are not publicly available. They are available from the
authors upon reasonable request.

\appendix

\section{The improved discrete model with pressure}
In the following, we derive the improved discrete model Eq.~\eqref{eq:improveddiscrete} in terms of pressure. We let the average pressure at a change of cross-section $n$ be $\bar{p_{n}} = \frac{1}{2}(p_{n}^{+} + p_{n}^{-})$ and half the pressure jump be $d_{n} = \frac{1}{2}(p_{n}^{+} - p_{n}^{-})$. Then we can express $p_{n}^{+}$ and $p_{n}^{-}$ in terms of $\bar{p_{n}}$ and $d_{n}$ with
\begin{align}
    p_{n}^{+} &= \bar{p_{n}} + d_{n}, \\
    p_{n}^{-} &= \bar{p_{n}} - d_{n}.
\end{align}
We use the expression for the pressure such that
\begin{align}
    p_{n+1}^{-} &= \cos(kd)p_{n}^{+} + \frac{\sin(kd)}{k}p_{n}^{'+}, \label{eq:pressure1} \\
    p_{n-1}^{+} &= \cos(kd)p_{n}^{-} - \frac{\sin(kd)}{k}p_{n}^{'-}. 
    \label{eq:pressure2}
\end{align}
Then using Eq.~\eqref{eq:pressure1} and Eq.~\eqref{eq:pressure2}, multiplying by $w_{n+1}$ and $w_{n}$ respectively then adding the two expressions, as well as utilizing Eq.~\eqref{eq:discontinuity11}, Eq.~\eqref{eq:discontinuity22}, $\bar{p_{n}}$ and $d_{n}$, we obtain the following equation,
\begin{equation}
\begin{split}
    \left[ w_{n+1} + w_{n}\right]&\cos(kd)\bar{p}_{n} = w_{n+1}\bar{p}_{n+1} + w_{n}\bar{p}_{n-1} - \frac{w_{n+1}L_{n+1}}{2\hat{w}_{n+1}}q_{n+1} \\ &+ \frac{w_{n}L_{n-1}}{2\hat{w}_{n-1}}q_{n-1} - \cos(kd)\left[ w_{n+1} - w_{n}\right] \frac{L_{n}}{2\hat{w}_{n}}q_{n} 
    \label{eq:perturbed1}
\end{split}
\end{equation}
where $\hat{w}_{n}$ is the smaller width between $w_{n}$ and $w_{n+1}$. Also subtracting Eq.~\eqref{eq:pressure1} from Eq.~\eqref{eq:pressure2} results in the expression
\begin{equation}
\begin{split}
    \bar{p}_{n+1} - \bar{p}_{n-1} &= \frac{L_{n+1}}{2\hat{w}_{n+1}}q_{n+1} + \frac{L_{n-1}}{2\hat{w}_{n-1}}q_{n-1} \\ &+ \left[ \frac{L_{n}}{\hat{w}_{n}}\cos(kd) + \frac{\sin(kd)}{k}\left[ \frac{1}{w_{n}} + \frac{1}{w_{n+1}}\right] \right]q_{n}.
    \label{eq:perturbed2}
\end{split}
\end{equation} Simplifying Eq.~\eqref{eq:perturbed1} and Eq.~\eqref{eq:perturbed2} into matrix form we obtain a perturbed eigenvalue problem
\begin{align}
    \cos(kd)\bar{\mathbf{P}} &= \mathbf{A}\bar{\mathbf{P}} + \mathbf{B}\mathbf{Q} \label{eq:perturbed3} \\
    \mathbf{C}\bar{\mathbf{P}} &= \mathbf{D}\mathbf{Q}
    \label{eq:perturbed4}
\end{align}
We remark that $\mathbf{A}$ is an $N \times N$ matrix. Next, $\mathbf{B}$ is an $N \times (N-2)$ matrix. $\mathbf{C}$ is an $(N-2) \times N$ matrix. Finally, $\mathbf{D}$ is simply a $(N-2) \times (N-2)$ matrix. The shapes of these matrices are due to the matrix depending on either pressure or flux and the Neumann BC we impose. We also note that Eq.~\eqref{eq:perturbed1} and Eq.~\eqref{eq:perturbed2} are in terms of $q_{n}$ and not in terms of $d_{n}$. This is to keep the expressions for Eq.~\eqref{eq:perturbed1} and Eq.~\eqref{eq:perturbed2} valid for the straight waveguide. The final consideration is the Neumann BC we impose. Since at the extreme edges $d_{0} = 0$ and $d_{N+1} = 0$, we can write that $p_{0}^{+} = \bar{p}_{0}$ and $p_{N+1}^{-} = \bar{p}_{N+1}$. Therefore, since at the boundary edges the velocity will vanish due to Neumann boundary conditions, $\bar{p}_{1} - d_{1} = \cos(kd)\bar{p}_{0}$ and $\bar{p}_{N} + d_{N} = \cos(kd)\bar{p}_{N+1}$ or $\bar{p}_{1} - \frac{1}{2\hat{w}_{1}}L_{1}q_{1}= \cos(kd)\bar{p}_{0}$ and $\bar{p}_{N} + \frac{1}{2\hat{w}_{N}}L_{N}q_{N} = \cos(kd)\bar{p}_{N+1}$.\newline
\newline
Using Eq.~\eqref{eq:perturbed3} and Eq.~\eqref{eq:perturbed4} we obtain a perturbed eigenvalue problem,
\begin{equation}
    \cos(kd)\bar{\mathbf{P}}= \mathbf{A}\bar{\mathbf{P}} + \mathbf{B}\mathbf{D}^{-1}\mathbf{C}\mathbf{\bar{P}},
    \label{eq:finalperturbed}
\end{equation}
\newline
\newline
with $\mathbf{A}$ being the matrix of the original discrete model and $\mathbf{B}\mathbf{D}^{-1}\mathbf{C} = D$ being the perturbed matrix containing $L_{n}$, the correction length.

\section{Robustness of eigenstates}
Section~\ref{sec:Robustness} shows how to preserve an eigenvalue. It is possible to maintain the robustness of any eigenstate when solving Eq.~\eqref{eq:Hdisorderedimproved}. To do this, we utilize Eq.~\eqref{eq:summation} and first-order perturbation theory for eigenvectors,
\begin{equation}
    	\sum_{n=1}^{N+1}
    	\left[
    	Q_j^{(0)T}C_nQ_m^{(0)}
    	\right]\hat\delta_n=0,
    	\qquad j\ne m.
    \label{eq:appendix:vector}
\end{equation}
These equations impose at most $N-1$ independent constraints on $N+1$ disorder variables. When the constraint matrix has full row rank, two variables remain free and the remaining $N-1$ are determined by these conditions. Preserving the eigenfrequency as well requires the additional constraint in Eq.~\eqref{eq:linearsystem}, leaving generically one free variable. In either case, the resulting perturbations must remain within the prescribed disorder bounds. 


\section{Form of the coefficient matrices, $C_{n}$}
\label{sec:form}
We derive the form of $D_{1}$ from a Taylor expansion of $D$ and take only the first order term such that Eq.~\eqref{eq:taylor} is satisfied. We can write $D_{1}$ as a summation such that
\begin{equation}
    D_{1} = \sum_{n=1}^{N+1}C_{n}\hat{\delta}_{n},
\end{equation}
where we define the matrices,
\begin{equation}
    \mathcal{Z}_{1} = \begin{pmatrix}
        0 & -c_{4}  & 0 & 0 \\
        -c_{4} & c_{1} & -c_{5} & 0 \\
        0 & -c_{5} & c_{1} & -c_{4} \\
        0 & 0 & -c_{4} & 0
    \end{pmatrix},
\end{equation}
and
\begin{equation}
    \mathcal{Z}_{2} = \begin{pmatrix}
        0 & -c_{6}  & 0 & 0 \\
        -c_{6} & c_{2} & -c_{3} & 0 \\
        0 & -c_{3} & c_{2} & -c_{6} \\
        0 & 0 & -c_{6} & 0
    \end{pmatrix},
\end{equation}
where,
\begin{align}
    c_{1} &= [-\frac{w_{B}L_{0}}{\sigma^{2}} + \frac{w_{B} d_{2}}{\sigma}]k\sin(kd), \\
    c_{2} &= [\frac{L_{0}}{\sigma} - \frac{w_{B}L_{0}}{\sigma^{2}} + \frac{w_{B}d_{1}}{\sigma}]k\sin(kd).
\end{align}
Here, $d_{1}$ and $d_{2}$ are determined from taking the Taylor series expansion of $
L_0(w_A+\varepsilon\hat{\delta}_n,w_B+\varepsilon\hat{\delta}_{n+1}) \approx L_{0}(w_{A},w_{B}) + \epsilon L_{1} + \mathcal{O}(\epsilon^{2})$. Then $L_{1}$ can be further split into coefficients which depend on $\hat{\delta}_{n}$ and $\hat{\delta}_{n+1}$ such that,
\begin{equation}
    L_{1} = d_{1}\hat{\delta}_{n+1} + d_{2}\hat{\delta}_{n}.
\end{equation}
Furthermore,
\begin{align}
    c_{3} &= [\frac{1}{\sigma} - \frac{w_{B}}{\sigma^{2}}], \\
    c_{4} &= [-\frac{w_{B}}{2\sigma^2}], \\
    c_{5} &= [\frac{1}{\sigma} - \frac{w_{A}}{\sigma^{2}}], \\
    c_{6} &= [-\frac{w_{A}}{2\sigma^2}].
\end{align}
Then $C_{n}$ is an $N \times N$ matrix and is defined such that the block matrix, $\mathcal{Z}_{1}$ is located inside $C_{n}$ where row 3, column 3 of $\mathcal{Z}_{1}$ is located at row $n$, column $n$ of $C_{n}$ when $n$ is odd. Likewise the block matrix, $\mathcal{Z}_{2}$ is located inside $C_{n}$ where row 3, column 3 of $\mathcal{Z}_{2}$ is located at row $n$, column $n$ of $C_{n}$ when $n$ is even. At the boundaries, when some elements of $\mathcal{Z}_{1}$ and $\mathcal{Z}_{2}$ are placed outside of the defined $N \times N$ form of $C_{n}$, we only include those elements of  $\mathcal{Z}_{1}$ and $\mathcal{Z}_{2}$ which are in the $N \times N$ matrix of $C_{n}$.
\newline

\section{Disordered eigenstate shape}
\label{ssec:Robustness of the eigenstates}

\begin{figure}[t]
	\centering
	\includegraphics[width=0.98\linewidth]{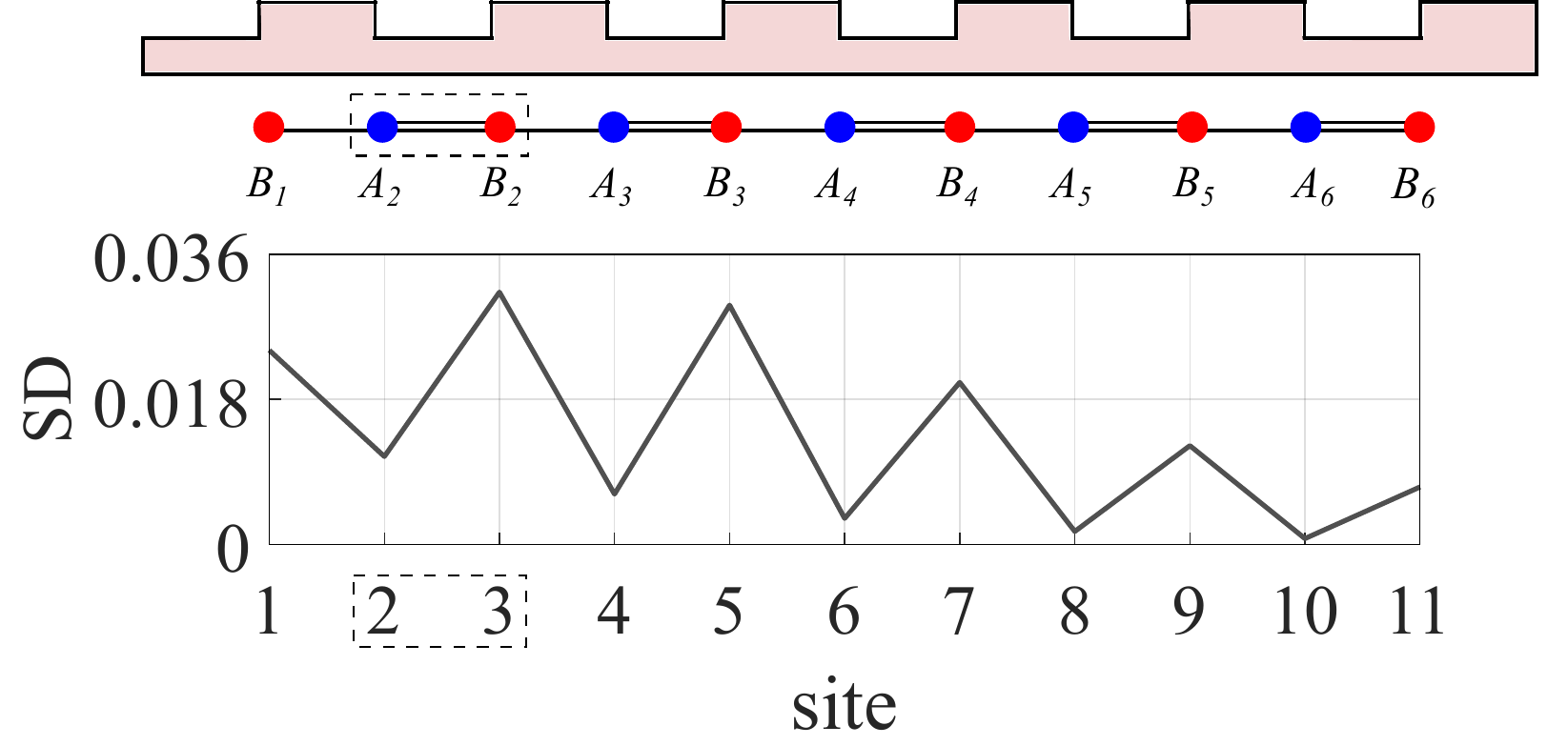}
	\caption{A schematic of an acoustic SSH waveguide, similar to Fig.~\ref{fig:inkscape_acousticssh2_cropped} (a), with $N_{S} = 12$ and its analogous SSH lattice model below and a unit cell indicated using the black dashed box with sub-lattice A (blue circles) and sub-lattice B (red circles). Below is the value of the standard deviation at each site for the edge mode eigenstate over multiple disorder realizations with the black dashed box indicating the site numbers corresponding to the unit cell indicated in the SSH lattice model. }
	\label{fig:inkscape_chiralpinching_cropped}
\end{figure}

For an odd number of sites, the unperturbed edge mode occupies only
sub-lattice $B$, with zero amplitude on sub-lattice $A$. This property is
unchanged by the uniform diagonal term in the improved model, since
$H_R=H_{\mathrm{SSH}}+\alpha I$ has the same eigenvectors as
$H_{\mathrm{SSH}}$. Disorder generally changes the mode shape, but the
variations are smaller on sub-lattice $A$ for the parameters considered
here, as illustrated in Fig.~\ref{fig:inkscape_chiralpinching_cropped}.
We explain this difference using first-order perturbation theory.

Writing $Q_m=Q_m^{(0)}+\epsilon Q_m^{(1)}+\mathcal{O}(\epsilon^2)$,
the first-order correction at site $l$ is
\begin{equation}
	Q_{m,l}^{(1)}
	=\sum_{\substack{j=1\\j\ne m}}^N
	\frac{Q_j^{(0)T}D_1Q_m^{(0)}}{E_m^{(0)}-E_j^{(0)}}
	Q_{j,l}^{(0)}.
	\label{eq:gf_fo_correction}
\end{equation}
Here the unperturbed eigenvectors are real and orthogonal, with
$Q_m^{(0)T}Q_m^{(1)}=0$. The eigenvalues are those of
$H_{\mathrm{SSH}}$, for which the edge mode has $E_m^{(0)}=0$.
The perturbation $D_1$ is evaluated at the unperturbed edge-mode
wavenumber. 

\begin{figure}[t]
	\centering
	\includegraphics[width=0.98\linewidth]{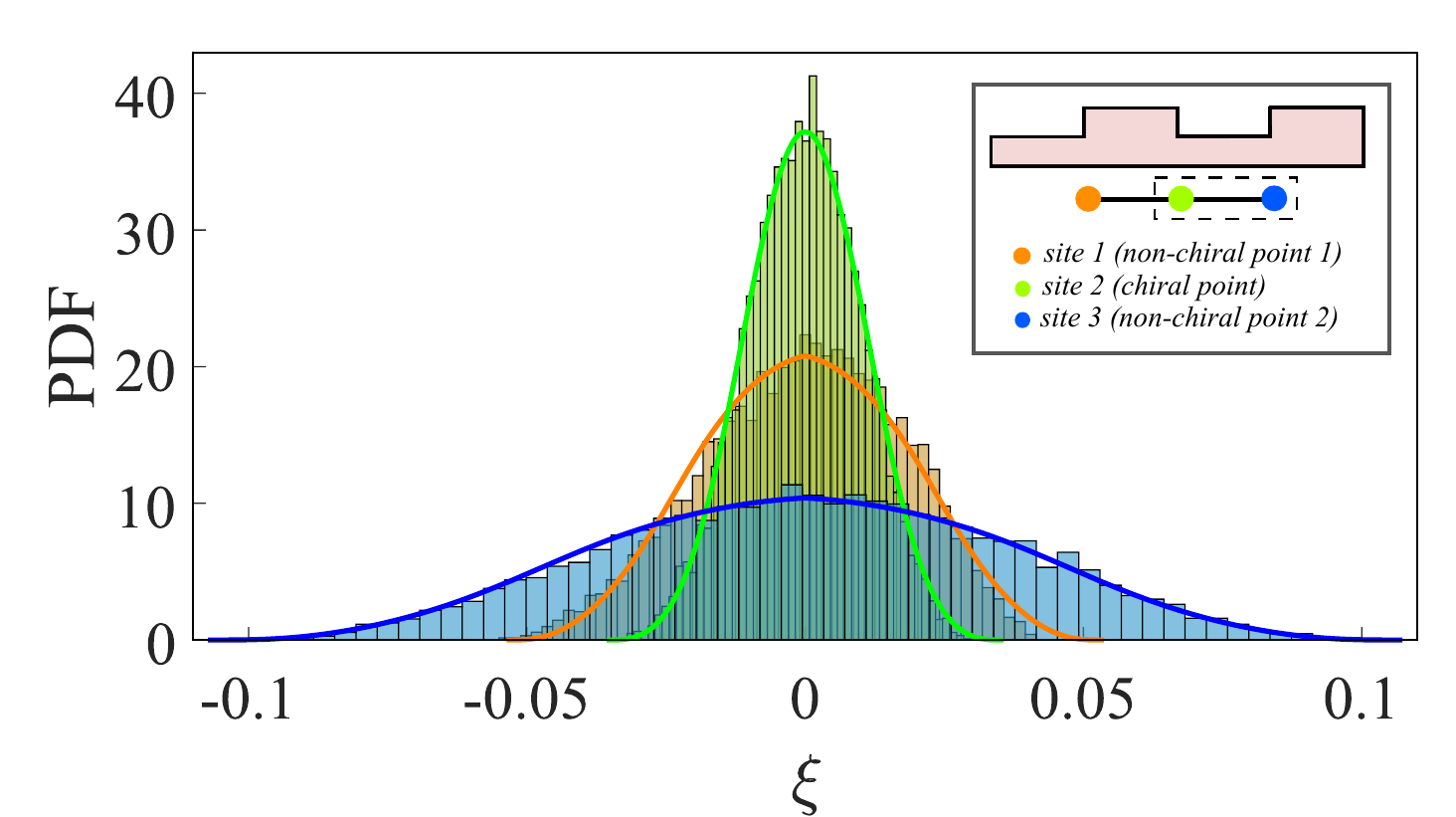}
	\caption{The probability density function (PDF) of the correction to each site for multiple disordered acoustic SSH waveguides where $N = 3$. The site 1, first sub-lattice $B$ point, histogram (orange) indicates the correction calculated using multiple disorder realizations and Eq.~\eqref{eq:Hdisorderedimproved} with its analytical equivalent (orange line) plotted using the general formula for the correction, $\xi_{l}$ Eq.~\eqref{eq:gf_fo_correction}, calculated from first order perturbation theory. Similar plots are shown for the sub-lattice $A$ point, site 2 (green) and the second sub-lattice $B$ point, site 3 (blue).}
	\label{fig:inkscape_chiralpinching1_cropped}
\end{figure}


The sub-lattice structure separates the two sources of mode-shape
variation: diagonal perturbations generate first-order amplitudes on
the initially empty sub-lattice $A$, whereas changes in the couplings
modify amplitudes on sub-lattice $B$. Thus, the smaller variations on
$A$ reflect the weaker diagonal contribution for the parameters studied.
When the near-field correction is neglected, the diagonal perturbation
vanishes and sub-lattice $A$ remains unoccupied, although the profile on
$B$ can still change.

The three-site example in Fig.~\ref{fig:inkscape_chiralpinching1_cropped}
illustrates this distinction. The correction at the central $A$ site
has a narrower distribution than those at the two $B$ sites; the
numerical histograms are compared with analytical probability densities
obtained from Eq.~\eqref{eq:gf_fo_correction}.

The same calculation gives the spread of the corrections over disorder
realizations. Using $D_1=\sum_{n=1}^{N+1}C_n\hat{\delta}_n$, write
$Q_{m,l}^{(1)}=\sum_{n=1}^{N+1}z_{ln}\hat{\delta}_n$, where
\begin{equation}
	z_{ln}=\sum_{\substack{j=1\\j\ne m}}^N
	\frac{Q_j^{(0)T}C_nQ_m^{(0)}}{E_m^{(0)}-E_j^{(0)}}
	Q_{j,l}^{(0)}.
\end{equation}
The matrices $C_n$ are defined in Appendix~\ref{sec:form}.
For independent perturbations uniformly distributed on $[-1,1]$,
the standard deviation of the first-order coefficient is
\begin{equation}
	\operatorname{SD}(\xi_l)
	=\left(\frac{1}{3}\sum_{n=1}^{N+1}z_{ln}^{\,2}\right)^{1/2}.
\end{equation}
\bibliography{main}

\end{document}